\documentclass[journal,twocolumn]{IEEEtran}

\usepackage{color}
\usepackage{graphicx}
\usepackage{amsfonts}
\usepackage{amsmath}
\usepackage{graphicx}
\usepackage{cite}
\usepackage{epsfig}
\usepackage{latexsym}
\usepackage{subfigure}
\usepackage{epstopdf}
\usepackage{color}
\usepackage{verbatim}
\usepackage{units}
\usepackage{amsthm}
\usepackage{hyperref}
\usepackage[shortlabels]{enumitem}
\usepackage{hyperref}
\usepackage{array, makecell}
\newcolumntype{P}[1]{>{\centering\arraybackslash}p{#1}}
\usepackage{blindtext}
\usepackage[shortlabels]{enumitem}

\begin{document}
\title{Ambient IoT: Small Devices, Big Questions}
\author{M.~Majid~Butt,~Abdurrahman Fouda

\thanks{M.~Majid~Butt and Abdurrahman Fouda are with Nokia Standards, Naperville, IL, USA. 
(e-mail: \{majid.butt, abdurrahman.fouda\}@nokia.com).
}
}

\maketitle

\begin{abstract}
Sustainability and energy efficiency are key to the success of 6th generation of wireless communication (6G). The internet of things (IoT) market has 
grown significantly in the last decade or so, but sustainability of tiny IoT devices is a major hurdle in massive deployment of these devices. The 3rd 
generation partnership project (3GPP) started discussing ambient IoT (A-IoT) devices for the first time in its Release 18 (Rel-18) and the work has 
progressed significantly since then. A-IoT is expected to be a bridge topic between 5G and 6G paving way for further sustainable innovative solutions. This 
article provides a comprehensive summary of 3GPP work progress in its Rel-19 and further advancements since then.  
\end{abstract}

\section{Introduction}
The Internet of Things (IoT) is a key growth area in the 5th generation (5G) of wireless communications, and it is envisioned that emergence of new verticals in 
the next few years will determine the commercial success of the 6th generation (6G) of mobile communications. However, a major hurdle in deployment and 
operation of a huge number of battery-operated IoT devices is the frequent need for battery replacement, which requires a large maintenance effort. To 
overcome this problem, ambient energy harvesting IoT (A-IoT) devices have been discussed in 3rd Generation Partnership Project (3GPP) \cite{AIoT_SA}.

The introduction of A-IoT devices has the potential to revolutionize the IoT market. The market projections indicate that IoT adoption will continue to rise 
across verticals, such as automobile sector, precision agriculture \cite{arun_aiot}, medical systems, consumer electronics and automated 
manufacturing. The global energy harvesting systems market is expected to grow at a compound annual growth rate 
(CAGR) of $9.8\%$ from 2024-2029 \cite{report_AIoT2}.

Energy harvesting communication is a matured technology and physical system design considerations, such 
as modulation, coding, waveform design, and radio resource allocation have been well investigated \cite{AIoT_resourceallocation}, 
\cite{AIoT_modulation}. However, this is the first time 
that any effort has been made in 3GPP to standardize such systems. 
3GPP specifications typically follow release cycles, where specifications are produced at the end of each cycle. 3GPP started studying the A-IoT topic in its 
Release 19 (Rel-19) with use cases specified in \cite{AIoT_SA}, while the RAN working group (WG) progress has been captured in \cite{AIoT_Nokia}. The 3GPP RAN 
WG studied key system design features in its Rel-19 in RAN1, RAN2, RAN3 and RAN4 (where each RAN group is responsible for specifications at a specific level) as 
described in the concluded technical report~\cite {AIoT_RANTR19}. The 3GPP RAN WGs have concluded the A-IoT specifications with the normative phase in Rel-19 
and captured them in~\cite{38391} and~\cite{38291}. 



\begin{figure*}[t!]
\centering
  	\includegraphics[width=5.5in]{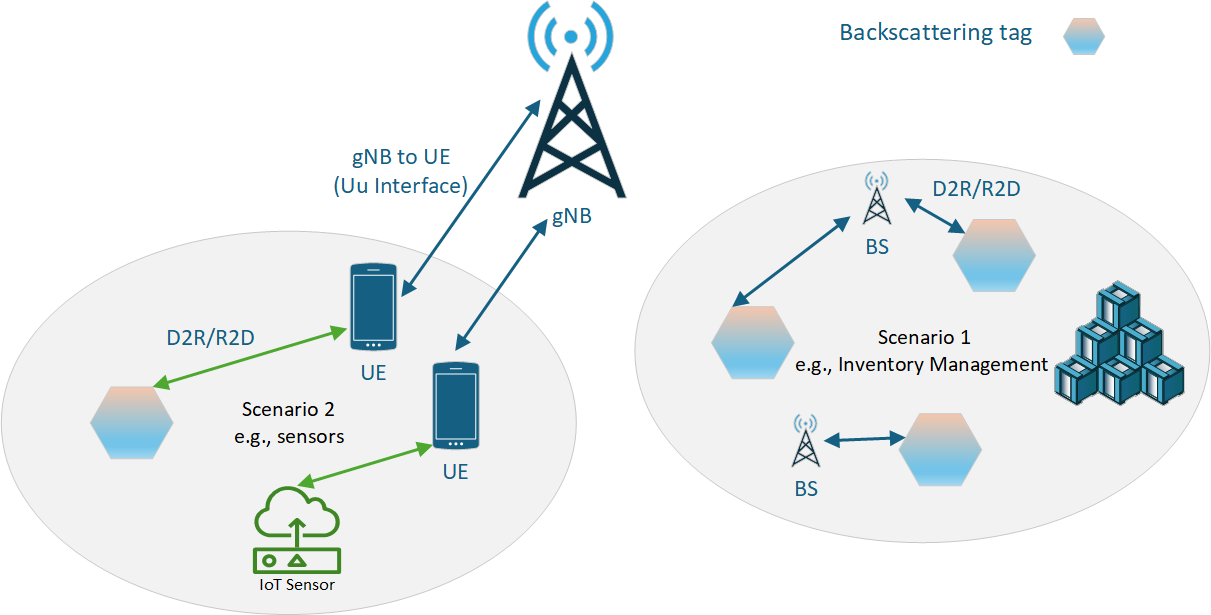}
   \caption{Deployment scenarios/topologies as defined in Rel-19.}
	\label{fig:topologies}
\end{figure*}

\section{Physical Layer Aspects}
\label{sec:RAN1}
For A-IoT, an extensive study and specification work have been conducted on various physical layer design aspects, which include definition 
of waveforms, modulation techniques, coding techniques, and multiplexing schemes.  

\subsection{A-IoT Device Types and Communication Topologies}
3GPP has defined two deployment scenarios for study in Rel-19 \cite{AIoT_RANTR19}. Deployment scenario 1 (D1) comprises indoor devices and indoor base stations 
(BS), while deployment scenario 2 (D2) includes indoor devices and outdoor BS. A typical example of a BS is a next-generation Node B (gNB) as shown in scenario 
2 in Fig.~\ref{fig:topologies}.

\begin{figure*}[ht!]
\centering
\includegraphics[width=6.5in]{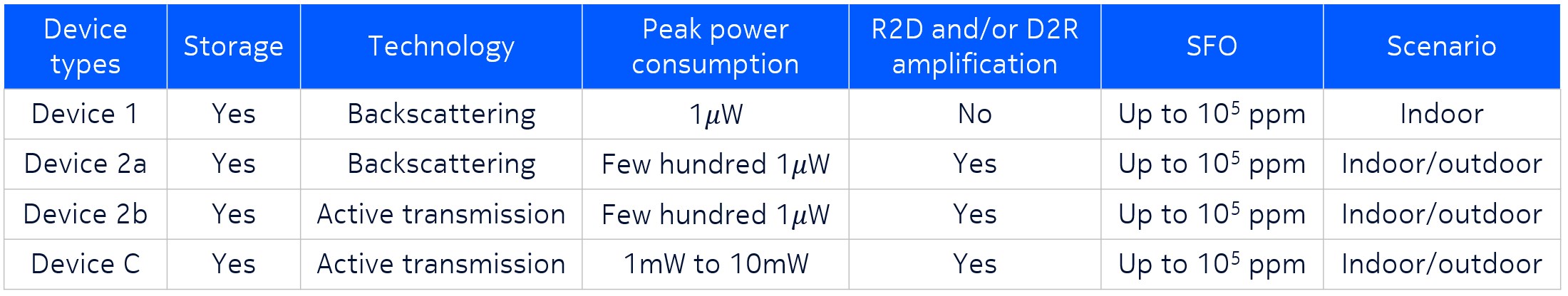}
\caption{A comparison of device types.}
\label{fig: device_type}
\end{figure*}

To support the two scenarios, various device types and communication topologies have been introduced. Fig.~\ref{fig: device_type} shows a classification of 
devices based on their capabilities, which include transmission technology, maximum power consumption, amplifying ability and sampling frequency offset (SFO). Two main technologies, 
backscattering and active internal transmission, differentiate these devices. Device type 1 is an example of backscattering technology (i.e., similar to a radio 
frequency identification (RFID) tag~\cite{RFID_spec}). Device type 2b is an example of a low-complexity sensor, with limited circuitry to generate low-power 
transmission. Device 1 has the lowest capabilities and the device types 2b and c with active transmission component have the highest capabilities in terms of coverage. 
As Fig.~\ref{fig:topologies} depicts, the gNB directly communicates with the device in topology 1, while this communication is performed via an intermediate 
node, such as a user equipment (UE), in topology 2. In both topologies, the node communicating directly with the A-IoT device is called a reader.

Physical layer in AIoT has been divided in two main parts. Physical device-to-reader channel (PDRCH) has been defined as the physical channel for the 
device-to-reader (D2R) link. Similarly, physical reader-to-device channel (PRDCH) has been defined as the physical channel for the reader-to-device (R2D) link.

\subsection{Physical Layer Aspects on D2R Link}
Given the limited capability of A-IoT devices, 3GPP has introduced On-Off Keying (OOK) and binary phase-shift keying (BPSK) for D2R modulation schemes. Manchester coding and convolutional code with generator polynomial of LTE (Long Term 
Evolution) convolutional code are adopted for line coding and channel coding schemes, respectively. To overcome the limited D2R coverage, D2R supports 
block-level repetition within a single PDRCH transmission on top of convolutional coding.

Time division multiplexing (TDM) has been considered as the baseline multiplexing scheme 
due to a large SFO of A-IoT devices, but frequency division multiplexing (FDM) and code division multiplexing have been studied to reduce collisions among A-IoT 
devices.

\subsection{Physical Layer Aspects on R2D Link}
 For the R2D link, the current orthogonal frequency division multiplexing (OFDM)-based NR waveforms, i.e., cyclic prefix 
 OFDM (CP-OFDM) and discrete fourier transform-spread OFDM (DFT-s-OFDM), are feasible. OFDM-based OOK waveform with OOK-1 for a single chip per symbol and OOK-4 
 for $M$-chip per symbol were studied, but in the end, 3GPP introduced OOK-4 only for R2D modulation scheme. 

For the R2D link, the A-IoT device may perform time synchronization using R2D preamble following the start indicator. However, due to timing errors, the device 
must continuously adjust its timing. To facilitate this, Manchester line coding scheme is introduced, as the device can utilize signal transitions at every chip 
boundary to achieve chip-level time tracking. 

\subsection{Impact of Energy Harvesting Feature}
Energy can be harvested from any natural source, however Radio Frequency (RF) energy harvesting is widely accepted energy source in 3GPP studies, as the network 
may not be able to control energy sources other than RF. A reader may not be able to know with any guarantee whether the device is available, but the network 
needs at least some information to support A-IoT data communications. For example, the readers should not indicate to the device to transmit a data packet 
requiring more than the accumulated energy.
3GPP has studied the on/off cycle of device operation. An A-IoT device may be unavailable while harvesting energy (OFF state), whereas in the ON state, it is 
fully operational and capable of receiving and transmitting data.

\section{Medium Access Control Layer Aspects}
\label{sec:RAN2}
The physical and medium access control (MAC) layer procedures are the functionalities that support the 3GPP A-IoT air interface protocol stack. The 3GPP Rel-19 
A-IoT MAC layer procedure 
starts with a service request the reader receives from the core network (CN) to trigger the A-IoT devices by starting the A-IoT paging procedure. Triggered 
devices then perform the A-IoT random access procedure to send their IDs and determine frequency/time resources that can be used for further data transmissions 
as needed.

\subsection{A-IoT Paging Procedure}
The A-IoT paging message, sent by a reader, indicates to devices that they need to respond. For device-originated by device-terminated trigger (DO-DTT) traffic, 
A-IoT paging is used not only to deliver data from the network to devices, but also to collect data from devices. 

The A-IoT paging message may contain the identifier of a device or group of devices being triggered to respond. The paging message can also indicate information for the triggered 
device(s) to determine the resource(s) to be used when responding to the paging through random access procedure.
The A-IoT paging message can include information to enable devices to avoid duplicate responses. 

Some of the key issues requiring further attention in Rel-20 include:
\begin{itemize}
  \item support of scenarios in which multiple readers may send A-IoT paging messages associated with the same transaction ID.
  \item multiplexing information with paging message.
  \item the device behavior if it gets a new service request while the procedure of another one is still ongoing. 
\end{itemize}

\subsection{A-IoT Random Access Procedure}\label{subsec_ra}
In A-IoT, an access occasion 
is defined as a resource in time and frequency that can be used by the device to send the initial message (i.e., random ID message) during a random access 
procedure. A set of occasions may be combined in a single access round to give access to multiple devices. 
Each occasion and round is indicated to the device via R2D message(s). 
In case of contention resolution failure, the reader is supported to indicate the device time/frequency resource(s) to use for re-access. In A-IoT, access, 
reaccess, and retransmissions are triggered by the reader, at least for DO-DTT traffic.

A-IoT also supports contention-free access with the network assigning dedicated resources to the device, which is useful when a particular device(s) may need to 
be triggered. The A-IoT device determines which access type to use based on the assistance information included in the A-IoT paging message. 
  
\subsection{Data Transmission Functionalities}
For handling data blocks of upper layers in MAC, segmentation functionality is supported for D2R transmissions, and it is left up to future discussions whether 
it can be supported for R2D messages. In contrast to legacy NR, sequence and segment numbers are not supported for A-IoT. The device indicates to the reader 
whether segmentation is enabled and whether a particular data segment is the last segment. The reader may trigger the device to retransmit a certain data 
segment, in case not received, within a certain D2R transmission.

\section{3GPP Rel-20}
\label{sec:future}
In 3GPP Rel-20, a set of study and work items is addressing A-IoT more comprehensively with the inclusion of outdoor scenarios and use cases (e.g., outdoor 
inventory, outdoor sensor, and outdoor command in~\cite{AIoT_SA}), additional indoor scenarios (e.g., indoor sensor in~\cite{AIoT_SA}), devices with 
capabilities to generate D2R transmission internally, devices with peak power consumption that ranges between 1-10 mW (i.e., device C), topology 2, and 
device-originated autonomous (DO-A) traffic types~\cite{Rel20SID, Rel20WID}.

\subsection{Physical Layer and Performance Evaluation}
The following are key considerations for the physical layer aspects:
\begin{itemize}
\item Changes to Rel-19 air interface to support new scenarios and use cases.
\item Evaluation of achievable cell edge data rate assuming a maximum distance between reader and device of 50-500 m, maximum transmit power between -3 to 5 
    dBm for device C, and between -20 to -10 dBm for device 2b.
\item Study of coexistence between devices 2b/C and NR/LTE UEs in outdoor scenarios (including the increased interference levels because of using device C).

\item	Enhancements of physical layer procedures considering energy harvesting/storage behavior and device-originated-autonomous (DO-A) traffic 
    types.
\item Reader mechanisms to provide information about device unavailability and assist in proximity determination.
\item Enhancements for device power consumption, coverage, and UL/DL data rates of the 3GPP A-IoT technologies.  
\item Specification of RF and RRM core requirements for supported A-IoT devices.
\item Specification of power control and collision handling procedures between the intermediate UE and gNB.
\end{itemize}

\subsection{MAC Layer}
The following are key considerations for the MAC layer aspects for topology 2 with the UE being the reader:
\begin{itemize}
\item Specification of necessary device-to-gNB airnterface procedures to enable the A-IoT operations.
\item Selection of one or more UE readers for providing the A-IoT service.
 \item Aspects related to radio resource allocation to UE readers for R2D/D2R communication in different UE radio resource control (RRC) states.
 \item A-IoT data handling mechanisms while reader UEs are performing handovers as well as during radio link failure.
 \item Aspects for data segmentation on R2D link and corresponding A-IoT retransmissions for failure handling.
\item Paging and random access procedure design for DO-A traffic.
\item A-IoT radio resource allocation of the UE reader. 
\item Necessary procedures for the reader to provide information to the device based on which the device may become available/unavailable~\cite{AIoT_RANTR19}.
\end{itemize}

\section{A-IoT Beyond Release 20}
\label{sect:beyond 20}
Rel-20 will help to bring us first set of specifications that include both active and passive devices with capability suiting to different use cases. We will 
have backscattering devices to cover indoor scenario while active devices might suit more to outdoor scenarios due to availability of abundant energy to harvest 
from non-RF energy resources. 

Some of the key challenges involve:
\begin{itemize}
  \item{\textbf{Authentication and Security of Devices:}} 3GPP networks are very secure thanks to well established security mechanisms. A-IoT 
      devices are low cost devices with small on-device memory. Any attempt to improve device security comes with associated increasing device cost while one of 
      the key motivation for A-IoT was to bring its cost down. This proposes a dilemma for A-IoT system design. To solve this, it perfectly makes sense 
      to specify different versions of A-IoT devices with different security layers and covering different market segments.
  \item{\textbf{Energy Availability:}} A key feature for A-IoT devices is unpredictability in availability of energy. The introduction of carrier wave (CW) generator is very 
      simple assumption for backscattering devices and require further studies. The CW source must be under network control to make network fully adaptive, 
      sustainable and efficient. Further, active devices could be designed to harvest energy from multiple energy sources. For instance, a device could 
      harvest energy from sunlight for most of the time, but it could also harvest energy from RF source as a backup option. The required signaling procedures 
      need to be established.
  \item{\textbf{Interference to 5G NR/6GR Devices:}} The introduction of device type C with higher peak power constraint requires careful interference 
      management mechanisms. On top of that, we have not considered impact of RF CW on the UEs. Any RF energy source causes much bigger 
      unwanted interference to communicating devices and regulation must step up to control power levels for RF energy source to protect cellular devices.
  \item{\textbf{Monetization of A-IoT:}} RFID is a well established technology and A-IoT needs to offer something different in terms of value it brings. A-IoT 
      technology promises increased range, more flexible deployment and better security as compared to RFID, however reducing cost is key to its business 
      success. 3GPP introduced A-IoT to cover the IoT market segment requiring least capable devices, below reduced capability devices (RedCap), and therefore, 
      technology cost has to be lower than both RedCap and RFID technologies.
\end{itemize}

\section{Conclusions}
\label{sec:conclusions}
This article provides a comprehensive overview of 3GPP A-IoT studies beyond Rel-19. Rel-20 will complement Rel-19, the first set of specifications for energy 
harvesting A-IoT devices. We summarize key Rel 19 specifications and outline the scope for the ongoing Rel-20 as well as 
future challenges beyond. Although A-IoT 
technology is in its early phase, we believe the technology will mature further and Rel-20 will lay ground for success of IoT technology in 6G.

\bibliographystyle{IEEEtran}
\bibliography{bibliography}

\end{document}